\documentclass[conference]{IEEEtran}
\IEEEoverridecommandlockouts
\usepackage[T1]{fontenc}

\usepackage{amsmath,amsfonts,bm}

\def\eqref#1{equation~\ref{#1}}

\def\1{\bm{1}}

\DeclareMathAlphabet{\mathsfit}{\encodingdefault}{\sfdefault}{m}{sl}
\SetMathAlphabet{\mathsfit}{bold}{\encodingdefault}{\sfdefault}{bx}{n}

\usepackage{cite}
\usepackage{url}
\usepackage{amsmath,amssymb}
\usepackage{booktabs}
\usepackage{makecell}
\usepackage{graphicx}
\usepackage{adjustbox}
\usepackage{microtype}
\usepackage[noupquote]{inconsolata}
\usepackage{float}
\usepackage{placeins}
\usepackage{tcolorbox}
\tcbuselibrary{listings,breakable}
\usepackage{listings}

\let\citep\cite

\usepackage[hidelinks]{hyperref}

\newcommand{\method}{\textsc{CodeLUP}}

\title{Localized Uncertainty in LLM-Generated Code: Hidden-State Signals for Hallucination Detection}

\author{
Yuzhe Ou$^{*}$,
Yifan Zhang$^{*}$,
Tianhao Wang$^{*}$,
Leyang Zeng$^{\ddagger}$,
Ryan Juramongkol$^{\S}$,
Haipeng Cai$^{\dagger}$,
and Feng Chen$^{*}$
\thanks{$^{*}$The University of Texas at Dallas, USA.}
\thanks{$^{\dagger}$University at Buffalo, USA.}
\thanks{$^{\ddagger}$Plano West Senior High School, USA.}
\thanks{$^{\S}$Coppell High School, USA.}
\thanks{Emails:
\{yuzhe.ou,yxz240001,tianhao.wang,ryan.juramongkol,feng.chen\}@utdallas.edu;
haipengc@buffalo.edu;
leyangzeng@gmail.com.}
}

\begin{document}

\bstctlcite{IEEEBSTcontrol}

\maketitle


\begin{abstract}
Response-level uncertainty can flag unreliable code generated by foundation models, but assessing code quality also requires locating faulty regions. We study \emph{block-level} hallucination detection by assessing aligned description--code blocks in step-wise solutions. \method{} trains lightweight supervised probes on hidden states from frozen large language models (LLMs) and compares them with training-free baselines. Our primary evidence comes from target-domain transfer: configurations selected by area under the precision--recall curve (AUPR) on the source-domain in-distribution (ID) test partition are applied unchanged to each target, without using target labels for selection. Across three reported Python cross-dataset directions, \method{} achieves the highest target AUPR among the methods compared in 12 of 16 cases (75.0\%). On non-reasoning backbones, it does so in 11 of 12 cases (91.7\%), with a median relative improvement of 34.7\% over the best baseline; results on reasoning-oriented backbones are mixed. It also achieves the highest average AUPR in both reported Python-to-C++ directions. The same ID test partition is used for configuration selection and reporting; on this partition, the selected probes lead in 27 of 28 backbone--dataset settings (96.4\%), with a median relative improvement of 59.7\% over the best baseline, but these ID results may be optimistic. Exploratory analyses most often favor LightGBM with code-span pooling at mid-to-late layers. Reusing hidden states from one generation pass requires much less scoring time than sampling-based alternatives. The anonymous artifact record is available at \url{https://figshare.com/s/db38769f4e50c8324ca9}.
\end{abstract}



\section{Introduction}

Large language models (LLMs) now support code generation, bug repair, and translation in developer workflows~\cite{chen2021evaluating,xu2022systematic,nguyen2022copilot,fan2023llmse,ross2023programmers}. Their output is not always reliable, making information quality a practical concern for generated software. A program may be syntactically valid and readable yet still violate the specification, mishandle an edge case, or call an invalid interface. Such errors are easy to miss when the faulty fragment is embedded in an otherwise plausible solution~\cite{evalplus,tian2024codehalu,liu2024exploring}.

Most uncertainty quantification (UQ) methods score a token, a sequence, or the complete response. Probability and entropy use model likelihoods, sampling-based methods compare repeated generations, and self-assessment methods ask the model to judge its answer~\cite{lmpolygraph,manakul2023selfcheckgpt,farquhar2024detecting}. These signals may identify an unreliable response without showing which step needs review. Semantically wrong code can also have high token probability, while sampling and verification require extra generations or model calls. We therefore study \emph{block-level hallucination detection}: for a step-wise solution, determine whether each aligned description--code block is a root cause of semantic failure.

Hidden states offer a complementary signal. Lightweight classifiers can recover information related to truthfulness and hallucination risk from frozen LLM representations~\cite{azaria2023internal,ji2024llm,orgad2025intrinsic}. Whether these signals localize semantic errors in code, transfer across datasets and languages, or remain reliable across representation and probe choices is still unclear.

\method{} treats each LLM as a frozen feature generator. It divides a step-wise solution into description--code blocks, extracts boundary and span-pooled hidden-state representations, and trains lightweight supervised probes to predict block correctness. We compare these probes with block-level adaptations of training-free probability, entropy, sampling, and self-assessment methods across six public code LLMs and five Python and C++ benchmark settings. Target-domain transfer provides our primary evidence: after selecting a configuration by source-domain ID test AUPR, we apply it unchanged without using target labels. Because the same ID test partition is used for configuration selection and ID reporting, the ID results may be optimistic.

Our contributions are:
\begin{itemize}
    \item We define localized hallucination detection for generated code as an information-quality task and label root-cause description--code blocks without assigning propagated failures to otherwise correct downstream blocks.
    \item Across the three reported Python cross-dataset directions, the source-selected \method{} detector achieves the highest target AUPR among the methods compared in 12 of 16 cases and in 11 of 12 cases on non-reasoning backbones; results on reasoning-oriented backbones are mixed. It also achieves the highest average AUPR in both reported Python-to-C++ directions.
    \item On the ID test partition used for both selection and reporting, the selected probes lead in 27 of 28 settings, with a median relative improvement of 59.7\% over the best baseline. These results are not an independent test estimate.
    \item Exploratory analyses most often favor LightGBM with code-span pooling at mid-to-late layers, while hidden-state scoring avoids the repeated generations used by sampling-based methods.
\end{itemize}

Hidden-state probing supports quality control for generated code, but it is not a code-generation method or a replacement for execution. Its use is also limited by transfer variability, annotation cost, and the need to train a separate probe for each backbone.

\section{Related Work}

UQ for generated text draws on likelihood and entropy, disagreement among samples, semantic uncertainty, and self-evaluation~\cite{halu_nlp_survey2023,liu2025uncertainty}. Maximum softmax probability is a standard confidence baseline~\cite{hendrycks2016baseline,xiao2019quantifying}, and LM-Polygraph implements a broader set of generation-time estimators~\cite{lmpolygraph}. Semantic uncertainty groups samples by meaning rather than surface form~\cite{farquhar2024detecting,ue_method_SE}; self-consistency and SelfCheckGPT compare sampled responses~\cite{wang2022self,manakul2023selfcheckgpt}. Most of these methods require no task-specific training, but they usually score tokens or complete responses, and sampling requires extra generations. We apply the same types of signals at the block level and compare them with supervised hidden-state probes.

Functional benchmarks and systematic evaluations show a persistent gap between plausible and correct generated code~\cite{chen2021evaluating,xu2022systematic,evalplus}. Studies of code hallucination also examine execution-based detection and taxonomies of semantic errors~\cite{tian2024codehalu,liu2024exploring}. Tests provide strong behavioral evidence when available, while fault localization asks which program region caused a failure~\cite{jones2002faultlocalization}. Following this fault-localization view, we divide step-structured generations~\cite{wei2022cot} into description--code units and label each unit that introduces an error.

Classifiers trained on frozen hidden states can predict statement truth and query-level hallucination risk~\cite{azaria2023internal,ji2024llm}. Other work finds that LLM representations encode information related to hallucination~\cite{orgad2025intrinsic}. \method{} studies these signals at the level of semantic correctness within a code block. We compare positions within a block, layers, and probe families, and test whether a probe trained on one dataset or language transfers to another.

\section{Approach}

We formulate block-level hallucination detection as supervised binary classification. Given a prompt $x = [x_1, \dots, x_m]$, an LLM generates a response $y = [y_1, \dots, y_n]$ autoregressively. Rather than score only the complete response, we divide a step-wise solution into blocks. Each block $B_k$ represents one step and usually contains a short natural-language description followed by code. Its label is $t_k \in \{0,1\}$, where $t_k=1$ denotes hallucinated content and $t_k=0$ denotes a correct block. This target is local: a correct block remains negative even when another block causes the complete response to fail. The detector assigns each block a hallucination score from information available during generation.

\begin{figure*}[t]
  \centering
  \includegraphics[width=\textwidth]{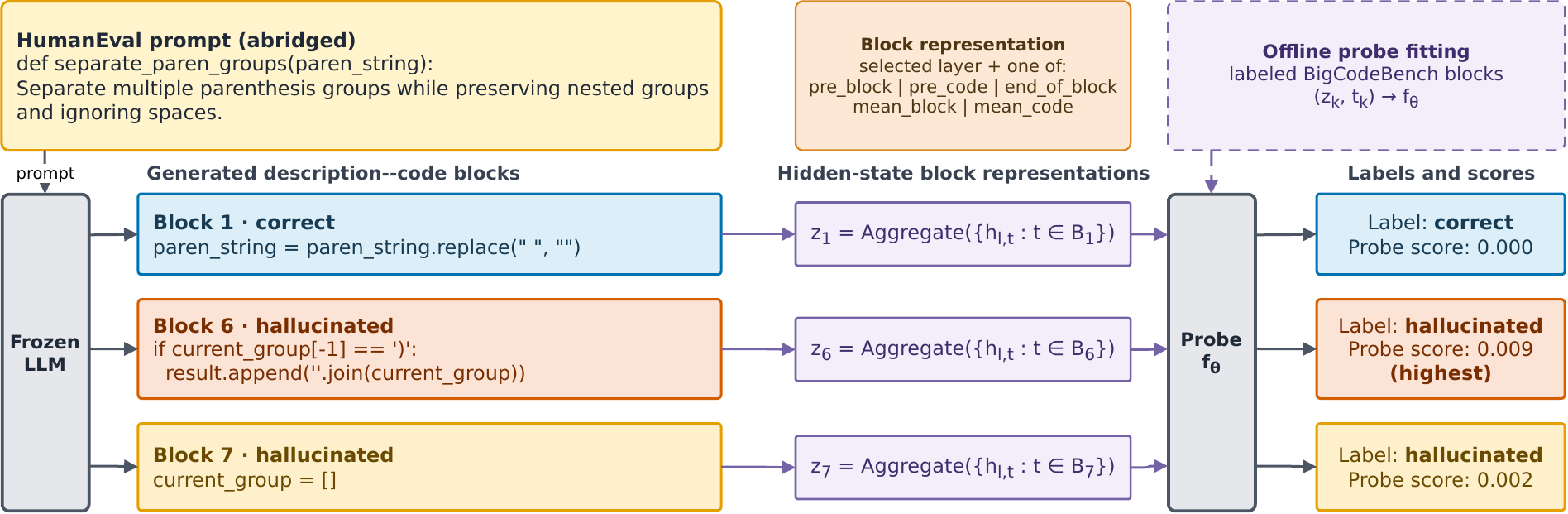}
  \caption{\method{} workflow on an illustrative BigCodeBench-to-HumanEval transfer example for Qwen2.5-Coder-7B-Instruct. In one generation pass, the frozen LLM produces structured blocks and hidden states; a selected representation maps each block to $z_k$, and the source-trained probe assigns a ranking score. Blocks~6 and~7 are labeled hallucinated, and Block~6 receives the largest score. Values are case-specific ranking scores, not calibrated probabilities.}
  \label{fig:codelup_workflow}
\end{figure*}

We keep the LLM frozen and train lightweight readouts on its internal representations. Let $h_{l,t} \in \mathbb{R}^d$ denote the hidden state returned at transformer layer $l \in \{1,\dots,L\}$ for token position $t$. For each block $B_k$, we build a fixed-dimensional representation $z_k \in \mathbb{R}^d$ from a selected layer and train a probe
\[
f_\theta : \mathbb{R}^d \rightarrow \mathbb{R}
\]
to produce a block-level score
\[
\hat{t}_k = f_\theta(z_k).
\]
Across a dataset of generated solutions, this yields training examples
\[
\mathcal{D} = \{(z_k, t_k)\}_{k=1}^N,
\]
where $N$ is the total number of labeled blocks. We do not update the backbone. These probes test whether a lightweight supervised classifier can extract hallucination-related signals from frozen representations. We use the classifier output as a ranking score, with larger values indicating greater hallucination risk. In particular, the LSVM output is a decision score rather than a calibrated probability; AUPR depends on the ordering, not probability calibration. Fig.~\ref{fig:codelup_workflow} illustrates training and inference on a retained transfer example.

\subsection{Block Segmentation and Representation}
The prompt requests numbered steps, each with a brief natural-language description followed by its code. The prompt therefore defines block boundaries during generation rather than requiring them to be inferred from arbitrary free-form code. In the tokenized response $y_{1:n}$, block $B_k$ occupies a contiguous interval $[i_k, j_k]$. A description span $[i_k^{\text{desc}}, j_k^{\text{desc}}]$ is followed by a code span $[i_k^{\text{code}}, j_k^{\text{code}}]$, satisfying
$i_k \le i_k^{\text{desc}} \le j_k^{\text{desc}} 
< i_k^{\text{code}} \le j_k^{\text{code}} \le j_k.
$
This split lets us represent the stated intent, its transition to implementation, and the code itself.

We test boundary and span representations. For block $B_k = [i_k, j_k]$, the three boundary positions are
\[
p_k^{\text{pre}} = i_k - 1,
\qquad
p_k^{\text{precode}} = i_k^{\text{code}} - 1,
\qquad
p_k^{\text{end}} = j_k.
\]
Under the token-position convention above, these are the state of the preceding token, the state preceding the first code token, and the state at the final token of the block. The boundary embeddings are
\[
z_k^{\text{pre}} = h_{l,p_k^{\text{pre}}},
\quad
z_k^{\text{precode}} = h_{l,p_k^{\text{precode}}},
\quad
z_k^{\text{end}} = h_{l,p_k^{\text{end}}}.
\]
They test whether the signal is available before the block, at the description--code boundary, or after the final block token has been processed.

To aggregate information across tokens, we also mean-pool over the complete block or only its code span:
\[
z_k^{\text{mean-block}} 
= \frac{1}{|B_k|} \sum_{t \in B_k} h_{l,t},
\qquad
z_k^{\text{mean-code}} 
= \frac{1}{|C_k|} \sum_{t \in C_k} h_{l,t},
\]
where $C_k = [i_k^{\text{code}}, j_k^{\text{code}}]$ is the code-token span. The full-block representation covers both the stated intent and implementation, whereas code-only pooling focuses on the executable span. These three boundary and two pooled embeddings give five representations, each evaluated separately.

\subsection{Probe Training and Layer-Wise Analysis}
We train a separate probe for every representation and transformer layer $l \in \{1,\dots,L\}$. This sweep compares token location, pooling, readout family, and depth, showing where block correctness is easiest to predict without assuming that one depth works for every backbone. In the experiments, probe family, representation, and layer are configuration hyperparameters selected by source-domain ID test AUPR; Section~\ref{sec:results} reports the resulting comparisons.

We evaluate logistic regression (LR), a linear support vector machine (LSVM), and LightGBM (LGBM)~\cite{ke2017lightgbm}. LR and LSVM test linear accessibility; LGBM adds a lightweight nonlinear readout. We use binary classification objectives and account for label imbalance.

At inference, the LLM generates one structured solution while exposing its hidden states. We segment the response, build the selected representation, and score each block with the corresponding per-backbone probe. Pairing each generator with its own readout avoids assuming that hidden spaces align across model families. No repeated sampling, auxiliary decoding, external verifier, or backbone update is required.

\section{Experimental Setting}

\subsection{Models and Datasets}
We evaluate six instruction-tuned LLMs with public weights, covering several model families, scales, and code-generation capabilities: Qwen2.5-Coder-7B-Instruct, Qwen2.5-Coder-14B-Instruct, and Qwen2.5-Coder-32B-Instruct~\cite{hui2024qwen25coder}; Phi-4~\cite{abdin2024phi4}; gpt-oss-20b~\cite{openai2025gptoss}; and DeepSeek-R1-Distill-Qwen-32B~\cite{deepseekai2025r1}. We group the three Qwen2.5-Coder models and Phi-4 as non-reasoning backbones and the two models that generate explicit reasoning traces, gpt-oss-20b and DeepSeek-R1-Distill-Qwen-32B, as reasoning-oriented backbones. Every model remains frozen.

The three Python benchmarks differ in size and task structure. HumanEval contains 164 function-level problems with input--output specifications~\cite{chen2021evaluating}; MBPP contains 974 short programming tasks stated in natural language~\cite{austin2021program}; and BigCodeBench contains 1,140 tasks involving diverse function calls and complex instructions~\cite{zhuo2024bigcodebench}. Together, they cover several levels of task complexity and distinct benchmark distributions.

We also use the C++ versions of HumanEval and MBPP from MultiPL-E~\cite{cassano2023multiple}, which provides matched tasks and tests across programming languages. The five settings are therefore HumanEval-Python, MBPP-Python, BigCodeBench-Python, HumanEval-C++, and MBPP-C++. We evaluate both in-distribution (ID) detection and transfer across datasets or languages.

\subsection{Block-Level Labeling}
\label{sec:block_labeling}
\begin{table*}[!t]
\caption{Inter-annotator agreement before and after discussion, averaged across all 30 backbone--dataset pairs.}
\label{tab:annotation_agreement}
\centering
\begin{tabular*}{\textwidth}{@{\extracolsep{\fill}}lcccc@{}}
\toprule
\textbf{Stage} & \textbf{Fleiss' $\kappa$} & \textbf{Krippendorff's $\alpha$} & \textbf{Mean Pairwise Agreement} & \textbf{Full Consensus Rate} \\
\midrule
Independent labeling & 0.3760 & 0.3763 & 0.8739 & 0.8110 \\
After discussion & 0.7041 & 0.7038 & 0.9554 & 0.9332 \\
\bottomrule
\end{tabular*}
\end{table*}

Our three-annotator protocol focuses on \emph{causal attribution}. Each generated solution is divided into step-wise description--code blocks (e.g., \texttt{\# Step 1}, \texttt{\# Step 2}, \dots). Annotators decide whether a block causes incorrect behavior or merely inherits an earlier error.

Three PhD-student annotators with programming experience first label each solution independently. They receive the problem statement, generated solution with block boundaries, unit-test summary, and a reference implementation when available. They then discuss anonymized disagreements in one round, after which majority vote determines the final label. This protocol lets us measure agreement both before and after discussion.

A block is hallucinated only if it directly introduces a bug, violates a task constraint, or adds content unrelated to the task. A downstream block remains correct if it would work with correct inputs and fails only because an earlier block produced a wrong intermediate value. This \emph{root-cause} rule avoids assigning one cascading error to several blocks. Imports, signatures, and scaffolding are judged against the task and complete solution; behavioral blocks are judged by their logic and causal role.

Execution guides but does not replace human judgment. Failing tests identify candidate regions, while passing tests support correctness only for tested inputs. For ambiguous outcomes such as timeouts, annotators compare against the reference implementation when available.

Table~\ref{tab:annotation_agreement} averages agreement over all 30 backbone--dataset pairs. All four measures improve after discussion, showing that the annotators resolved many initial differences in fault attribution. We use the post-discussion majority vote as the final annotation.

\subsection{Baselines and Evaluation Protocol}
We compare against training-free UQ methods implemented with LM-Polygraph~\citep{lmpolygraph}: maximum softmax probability (MSP)~\citep{hendrycks2016baseline}, mean token probability (MTP), mean token entropy (MTE)~\citep{ue_method_PP}, perplexity (PP), and Monte Carlo sequence entropy with and without length normalization (MCSE/MCNSE)~\citep{malinin2020uncertainty}. P(True) and verbalized confidence (VC) elicit self-confidence~\citep{kadavath2022lmknows}; SelfCheckGPT-NLI and SelfCheckGPT-Prompt compare a primary block with sampled alternatives~\citep{manakul2023selfcheckgpt}. Each baseline conditions on the prompt and preceding blocks and scores the same block $B_k$ as the probe.

Because hallucinated blocks are sparse, AUPR is our primary metric. We compare methods on the same labeled blocks within each setting; cross-setting summaries use wins, ranks, and relative improvements rather than raw AUPR alone. We also computed AUROC as a secondary check, but omit its plots to meet the ten-page limit; the omitted results do not change the main qualitative conclusions. We use a training/ID-test split: HumanEval uses 70\%/30\%, and MBPP and BigCodeBench use 80\%/20\%. Candidate probes are fit on the training portion. We select the probe family, representation, and hidden layer by AUPR on the held-out ID test portion and report that same AUPR. This partition therefore serves for both configuration selection and reporting, so the ID results may be optimistic. For transfer, we apply the configuration chosen by source-domain ID test AUPR unchanged to the target dataset or language setting; no target labels are used to choose it. The 28-setting ID summary omits DeepSeek-R1-Distill-Qwen-32B/HumanEval and gpt-oss-20b/HumanEval, whose generated-response hallucination rates are 0.00\% and 2.60\%, respectively.

All generations use greedy decoding, and hidden states are retained from that generation pass. We train LR, LSVM, and LGBM probes on fixed embeddings, accounting for label imbalance. For each probe family, we use library defaults for the numeric classifier hyperparameters. Probe family, representation, and layer are instead selected by ID test AUPR as described above.

\section{Results}
\label{sec:results}

RQ1 examines in-distribution (ID) results after configuration selection. RQ2 evaluates transfer across datasets and programming languages and provides our primary evidence. RQ3 compares representations, probe families, and layers. We close with inference cost.

\subsection{Embedding Visualization}
\begin{figure*}[t]
  \centering
  \includegraphics[width=\linewidth]{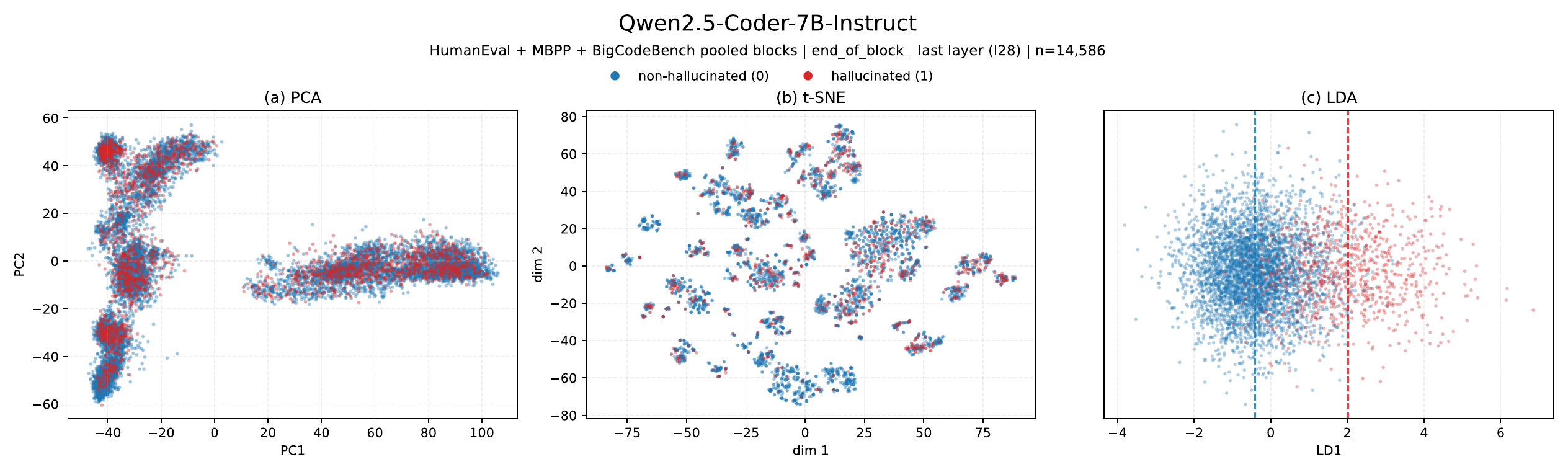}
  \caption{PCA, t-SNE, and LDA projections of Qwen2.5-Coder-7B-Instruct block embeddings. Only the supervised LDA projection shows clear label separation.}
  \label{fig:embvis_qwen7b}
\end{figure*}

Fig.~\ref{fig:embvis_qwen7b} projects labeled block embeddings from Qwen2.5-Coder-7B-Instruct. Correct and hallucinated blocks overlap under PCA and remain mixed in the local neighborhoods shown by t-SNE, whereas supervised LDA separates them more clearly. Because LDA uses the labels, this result shows only that the embeddings contain a label-aligned direction; it does not mean that the two classes cluster naturally. A learned readout can use this direction even when it is not among the dominant sources of unsupervised variation.

\subsection{RQ1: In-Distribution Signal Accessibility}
\label{sec:rq1_hidden_signals}

All methods score the same generations and block boundaries. HumanEval uses a 70\%/30\% training/ID-test split because of its low hallucination rate; MBPP and BigCodeBench use 80\%/20\%. Candidate probes are fit on the training portion. We then select the probe family, layer, and representation by AUPR on the held-out ID test portion and report that same AUPR. The ID comparison may therefore be optimistic and should not be read as independent test performance. The baselines are also training-free, so the comparison does not hold supervision fixed.

\begin{figure*}[t]
    \centering
    \includegraphics[width=\linewidth]{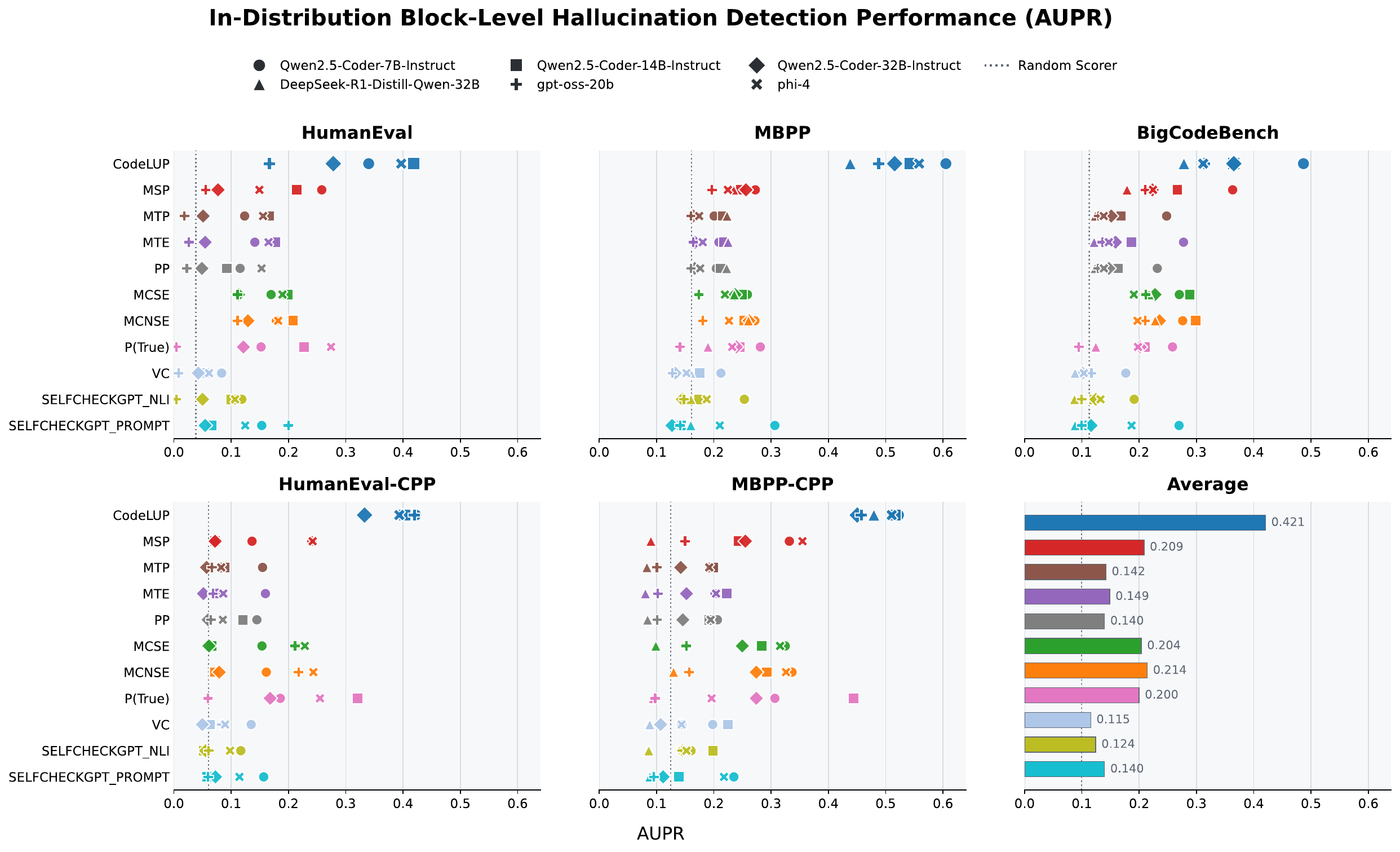}
    \caption{ID block-level hallucination-detection AUPR on the held-out partition used for both configuration selection and reporting, with backbone-specific results and overall method averages.}
    \label{fig:id_aupr_integrated}
\end{figure*}

On this partition, Fig.~\ref{fig:id_aupr_integrated} shows that \method{} achieves the highest AUPR among the methods compared in 27 of 28 backbone--dataset settings (96.4\%), with a median relative improvement of 59.7\% over the best baseline. Its average rank is 1.00 on MBPP, BigCodeBench, HumanEval-C++, and MBPP-C++, and 1.20 on HumanEval. These results cover both languages and several model families and scales.

The strongest baseline varies among MCNSE, MSP, MCSE, and P(True). MCNSE is the most stable of these baselines by average rank, ranging from 2.50 on MBPP-C++ to 3.80 on HumanEval-C++; \method{} remains between 1.00 and 1.20 across the five dataset--language settings. These ranks compare methods within a setting and complement the absolute AUPR values rather than making AUPR directly comparable across datasets. Likelihood can remain high for fluent but semantically wrong code; sample disagreement reveals instability but may not identify the causal block; and self-assessment depends on model calibration. The selected probe has the highest AUPR in most ID settings, but because it was selected on the same reported metric, this comparison is descriptive rather than an independent performance estimate.

\subsubsection{Qualitative Localization}
The illustrative transfer example in Fig.~\ref{fig:codelup_workflow} complements the aggregate results: the largest score identifies Block~6, which applies a completion rule without tracking nesting depth, while the subsequent reset in Block~7 receives a smaller elevated score. The displayed correct block receives zero. As a single case, the figure illustrates localization behavior rather than score calibration or typical-case frequency.

\subsection{RQ2: Cross-Dataset and Cross-Language Transfer}
\label{sec:rq2_generalization}

Within Python, we evaluate two transfers into HumanEval, from MBPP and BigCodeBench, and one transfer from BigCodeBench to MBPP. Cross-language evaluation uses both directions for the HumanEval and MBPP Python/C++ pairs. Candidate probes are fit on the source training portion; probe family, layer, and representation are chosen by source-domain ID test AUPR and then applied unchanged to the target. No target labels are used to choose the configuration. We therefore use target AUPR as the primary transfer result, although configuration selection still uses source-domain labels.

\subsubsection{Cross-Dataset Results}
\begin{figure*}[t]
    \centering
    \includegraphics[width=\linewidth]{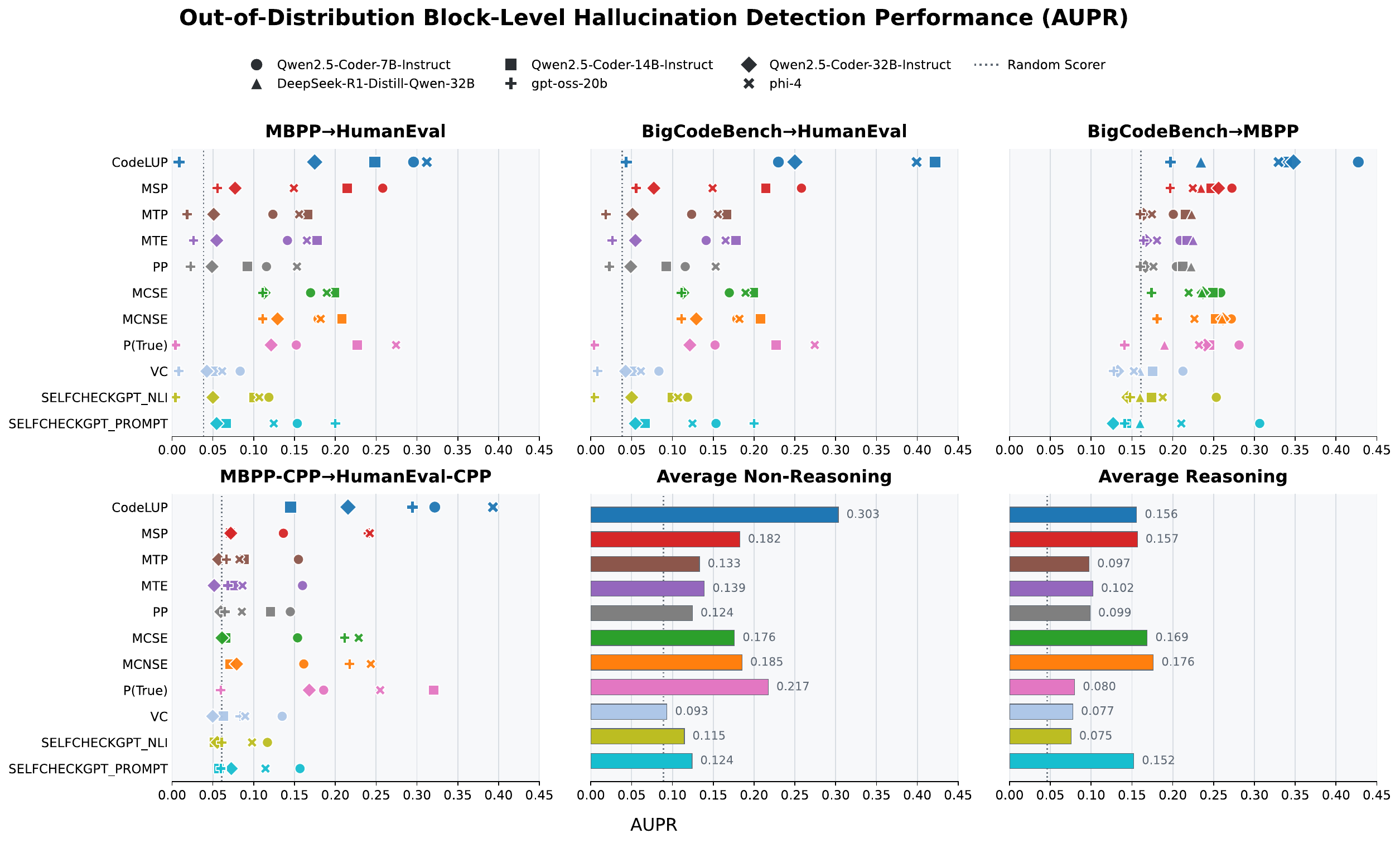}
    \caption{Cross-dataset target-domain AUPR. The first three panels are the Python directions used in the 16-setting aggregate; the fourth is the additional MBPP-C++$\rightarrow$HumanEval-C++ result. Bottom panels aggregate non-reasoning, reasoning, and all backbones.}
    \label{fig:ood_aupr_integrated}
\end{figure*}

Across the 16 reported cases spanning the three Python transfer directions, \method{} achieves the highest target AUPR among the methods compared in 12 (75.0\%). The extra C++ direction shown in Fig.~\ref{fig:ood_aupr_integrated} is not part of this denominator. On the four non-reasoning backbones, \method{} leads in 11 of 12 cases (91.7\%), with a median relative improvement of 34.7\% over the best baseline, and ranks 1.00, 1.25, and 1.00 across the three directions.
For comparison, MCNSE ranks 3.25, 3.25, and 3.00 on the same directions, while P(True) ranks 3.25, 3.25, and 3.50. The non-reasoning result therefore reflects consistent behavior across all three source--target pairs rather than one favorable transfer.

\subsubsection{Reasoning-Oriented Backbones}
On the reasoning-oriented backbones, \method{} ranks 8.00, 5.00, and 2.50 across the three directions. SelfCheckGPT-Prompt ranks first on both transfers into HumanEval but falls to 9.75 on BigCodeBench$\rightarrow$MBPP. In that third direction, MCNSE ranks first at 2.00 and \method{} follows at 2.50. The reversal shows that SelfCheckGPT-Prompt's advantage is tied to particular transfer directions rather than reasoning backbones in general. The source-selected detector therefore leads in most non-reasoning cases, but its weaker results on reasoning-oriented backbones make target-domain evaluation important before reuse.

No training-free baseline ranks consistently across every evaluated transfer. MSP, MTP, MTE, and perplexity are inexpensive, but their ranks vary by source--target pair. Among the sampling baselines, MCNSE has the most consistent ranks across these directions. P(True) ranks near the top on some non-reasoning backbones but lower on reasoning-oriented backbones, while SelfCheckGPT-Prompt shows the reverse pattern for transfers into HumanEval. These reversals motivate reporting results by backbone family rather than relying only on one aggregate.

The secondary AUROC ranks preserve this split: across the same three transfers, \method{} ranks 1.75, 1.00, and 1.00 on non-reasoning backbones, compared with 9.00, 5.00, and 4.50 on reasoning-oriented backbones.

\subsubsection{Cross-Language Results}
\begin{figure*}[t]
    \centering
    \includegraphics[width=\linewidth]{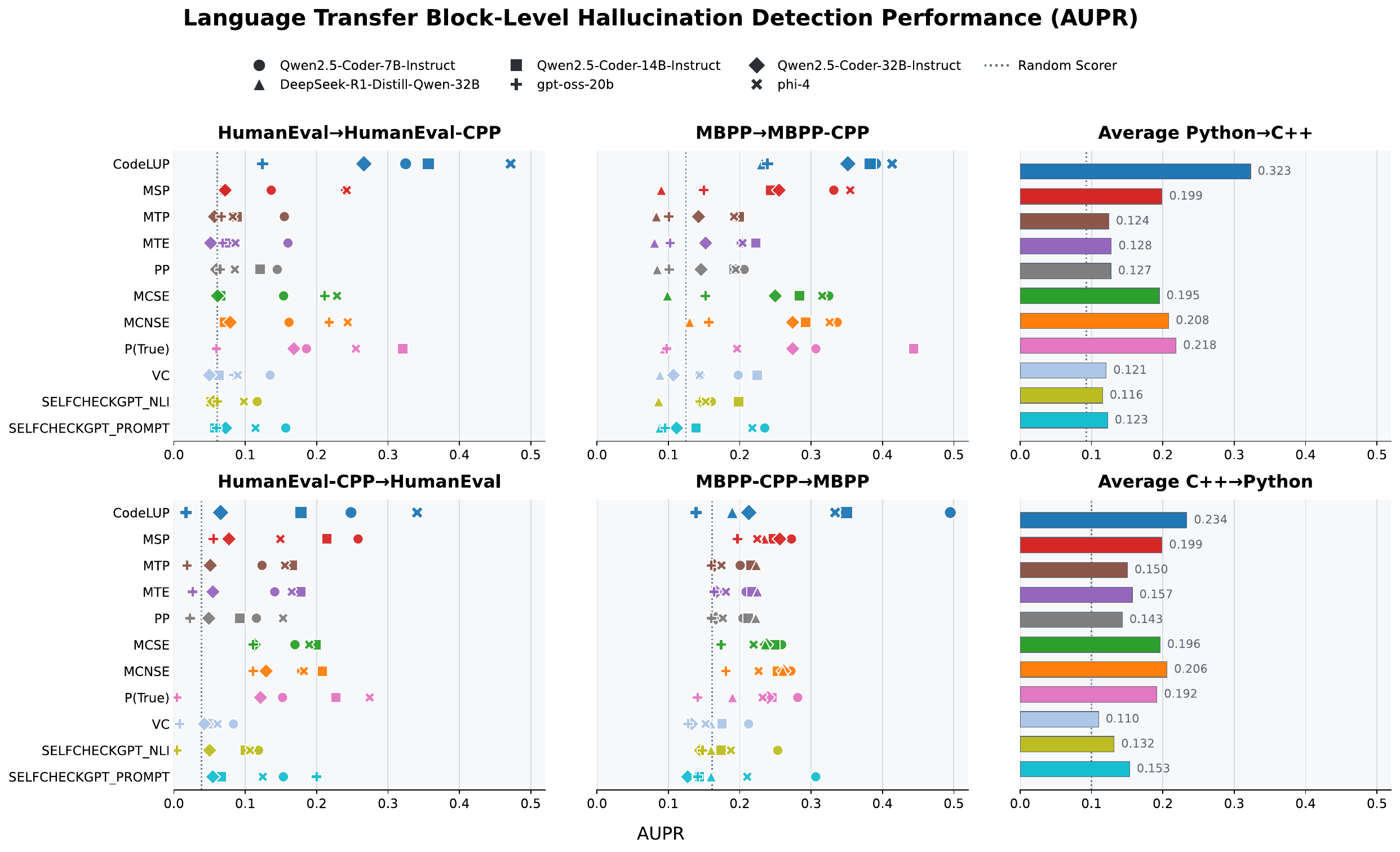}
    \caption{Cross-language target-domain AUPR on matched Python$\leftrightarrow$C++ benchmark pairs, with backbone-specific and directional averages.}
    \label{fig:lt_aupr_integrated}
\end{figure*}

For Python$\rightarrow$C++, \method{} achieves the highest average AUPR among the methods compared in Fig.~\ref{fig:lt_aupr_integrated}, with ranks of 1.60 on HumanEval$\rightarrow$HumanEval-C++ and 1.17 on MBPP$\rightarrow$MBPP-C++. On these matched tasks, the source-selected probe retains useful ranking information after the programming language changes.

The reverse direction is weaker: \method{} ranks 4.20 and 4.50, while MCNSE ranks first at 2.70 and 2.33; MCSE and MSP are also competitive. The directional change is substantial: \method{} moves from 1.60 to 4.20 on the HumanEval pair and from 1.17 to 4.50 on the MBPP pair. Variation is largest for gpt-oss-20b and DeepSeek-R1-Distill-Qwen-32B. Across these four directions, sampling-based variability measures rank higher than verbalized confidence: VC and the SelfCheckGPT variants are generally weak, and P(True) is competitive only in some Python-to-C++ settings. These results support transfer in the evaluated directions, not a language-invariant detector.

The matched benchmark pairs hold the task collection fixed while the language changes. The directional asymmetry suggests sensitivity to the source language and motivates target-domain evaluation before reuse.

\subsection{RQ3: Exploratory Probe Configuration Analysis}
\label{sec:rq3_probe_config}

We compare LR, LSVM, and LGBM with three boundary representations (\texttt{pre\_block}, \texttt{pre\_code}, and \texttt{end\_of\_block}) and two pooled representations (\texttt{mean\_block} and \texttt{mean\_code}). For each probe--representation pair, the layer is selected by source-domain ID test AUPR. Because we interpret the family--representation patterns using target results, this analysis is exploratory rather than a validated selection rule.

\begin{figure*}[!t]
  \centering
  \includegraphics[width=0.56\linewidth]{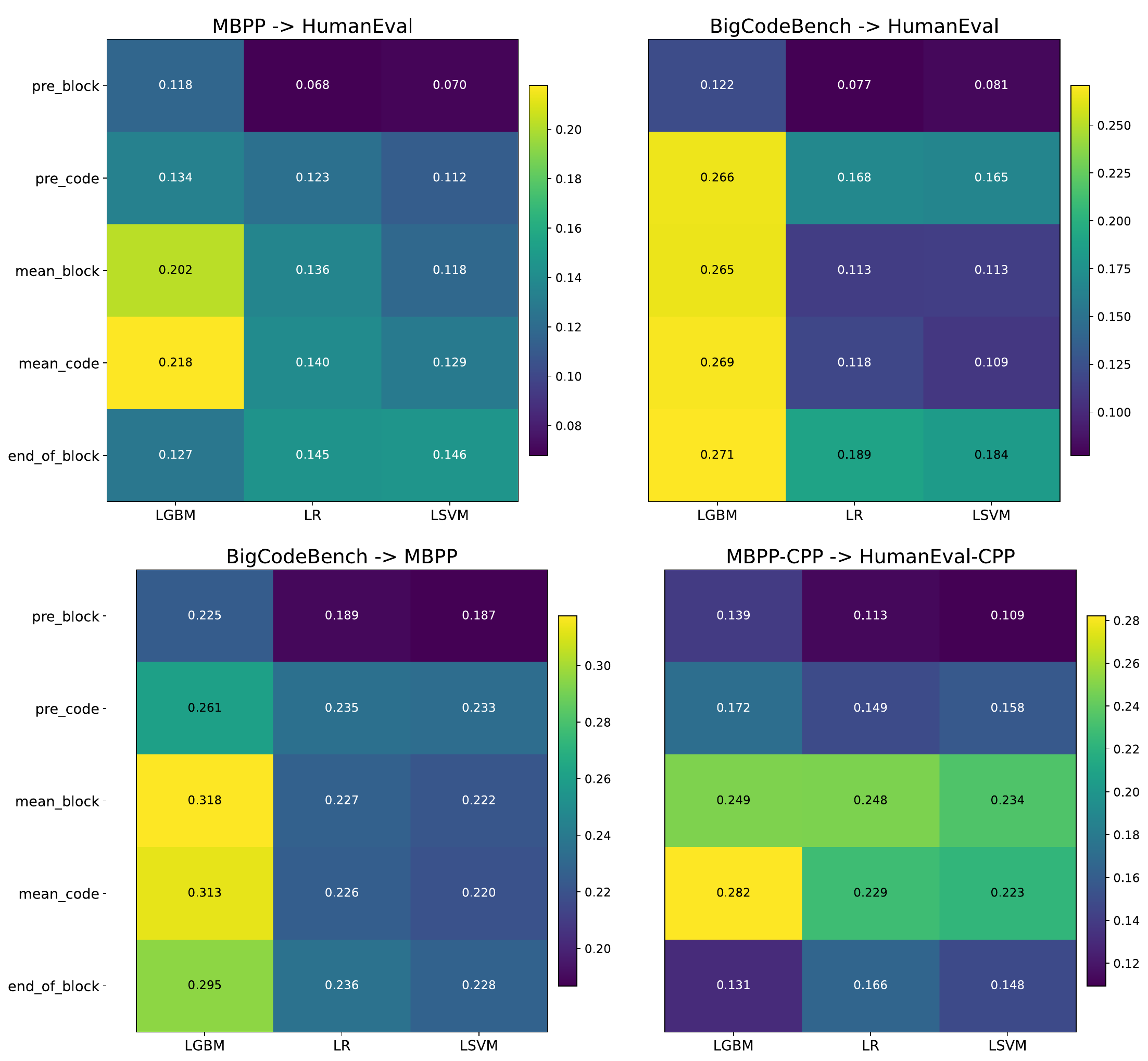}
  \caption{Exploratory target-transfer AUPR by representation (rows) and probe family (columns), after layer selection by source-domain ID test AUPR.}
  \label{fig:ood_interaction_aupr}
\end{figure*}

In this comparison (Fig.~\ref{fig:ood_interaction_aupr}), LGBM paired with \texttt{mean\_block} or \texttt{mean\_code} most often achieves the highest target AUPR among the configurations tested. Linear probes over boundary states generally yield lower AUPR, so performance varies with both the probe and representation. Span pooling does not improve every readout uniformly, nor is LGBM best with every representation; the figure suggests a useful starting configuration, not a rule for every setting.

The span-pooling results suggest that useful information is distributed across tokens rather than concentrated at one boundary. For LGBM, \texttt{mean\_code}/\texttt{mean\_block} AUPR is 0.218/0.202 when transferring from MBPP to HumanEval, 0.269/0.265 from BigCodeBench to HumanEval, and 0.313/0.318 from BigCodeBench to MBPP. These results support span pooling, but not a consistent advantage for code-only pooling over full-block pooling.

LGBM's advantage suggests that a modest nonlinear readout captures structure missed by the linear probes, although LR and LSVM remain competitive in some settings. Since all three probes use the same frozen features, this comparison changes readout capacity without adapting the generator.

\begin{figure*}[!t]
  \centering
  \includegraphics[width=0.97\linewidth]{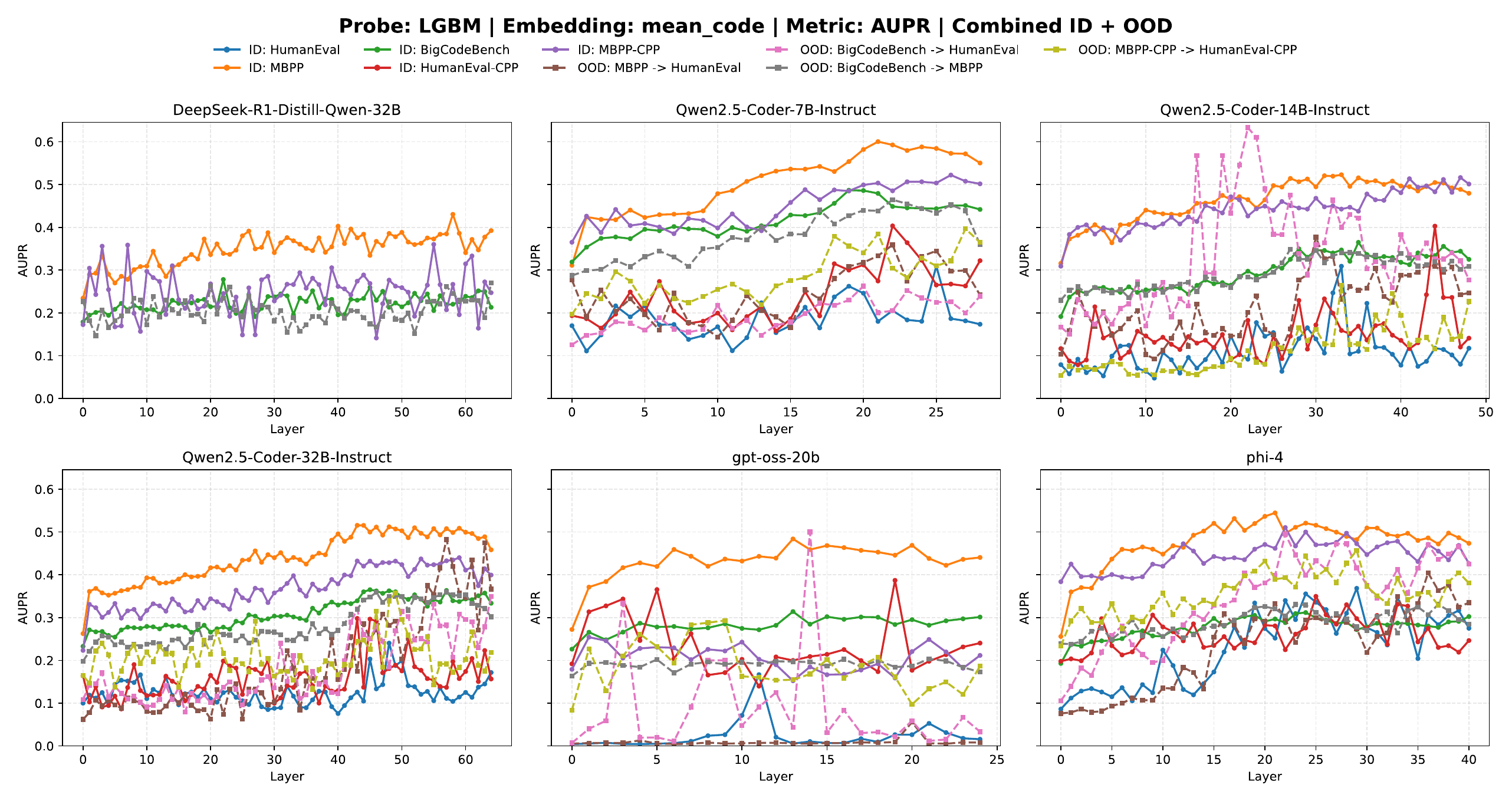}
  \caption{Layer-wise AUPR for LGBM with \texttt{mean\_code}; panels show backbones and curves show ID datasets or transfer directions.}
  \label{fig:curve_meancode}
\end{figure*}

For LGBM with \texttt{mean\_code}, AUPR generally peaks or plateaus in mid-to-late layers (Fig.~\ref{fig:curve_meancode}). Early layers are less informative, but the final layer is not consistently best. A fixed last-layer rule therefore does not fit every setting.

Absolute layer indices are not comparable across backbones of different depths. We select depth separately for each backbone by source-domain ID test AUPR without using target labels. Because that same source AUPR is reported for ID, the ID layer comparison is not an independent test result. LGBM with code-span pooling is a useful starting point, but no single depth works for every model.

\subsection{Inference Cost}
\label{sec:cost_tradeoff}

Table~\ref{tab:inference_time_full} reports added uncertainty-scoring time per HumanEval task. \method{} pools hidden states retained during generation and applies a lightweight probe. Our MSP implementation performs an additional scoring forward pass; sampling and self-consistency methods require repeated generation or verification.

\begin{table*}[t]
\caption{Per-task uncertainty-scoring time on HumanEval in seconds; lower is better, and bold marks the lowest value in each column.}
\label{tab:inference_time_full}
\centering
\setlength{\tabcolsep}{2pt}
\begin{tabular*}{\textwidth}{@{\extracolsep{\fill}}lcccccc@{}}
\toprule
\textbf{Method}
& \makecell{\textbf{Qwen2.5-Coder-}\\\textbf{7B-Instruct}}
& \makecell{\textbf{Qwen2.5-Coder-}\\\textbf{14B-Instruct}}
& \makecell{\textbf{Qwen2.5-Coder-}\\\textbf{32B-Instruct}}
& \makecell{\textbf{DeepSeek-R1-}\\\textbf{Distill-Qwen-32B}}
& \textbf{gpt-oss-20b}
& \textbf{Phi-4} \\
\midrule
CodeLUP & \textbf{0.003} & \textbf{<0.001} & \textbf{<0.001} & \textbf{<0.001} & 0.019 & \textbf{<0.001} \\
MSP & 1.409 & 1.469 & 2.559 & 12.907 & 6.150 & 1.115 \\
MTP & 0.006 & 0.006 & 0.008 & 0.030 & 0.015 & 0.004 \\
MTE & 0.006 & 0.007 & 0.010 & 0.042 & 0.014 & 0.005 \\
PP & 0.007 & 0.007 & 0.012 & 0.031 & 0.020 & 0.005 \\
MCSE & 36.265 & 43.982 & 349.100 & 118.600 & 63.522 & 44.790 \\
MCNSE & 33.165 & 43.495 & 347.100 & 119.000 & 55.723 & 36.306 \\
P(True) & 1.086 & 1.067 & 3.241 & 2.169 & 5.153 & 0.996 \\
VC & 0.796 & 2.163 & 8.658 & 5.891 & 7.360 & 4.312 \\
SelfCheckGPT-NLI & 29.873 & 44.177 & 347.000 & 116.800 & 58.515 & 28.347 \\
SelfCheckGPT-Prompt & 35.986 & 54.816 & 353.800 & 146.200 & 96.645 & 38.771 \\
\bottomrule
\end{tabular*}
\end{table*}

\method{} averages about 0.004 seconds per task and has the lowest entry on five of the six backbones. On gpt-oss-20b, MTE and MTP take 0.014 and 0.015 seconds, respectively, compared with 0.019 seconds for \method{}; PP is similar at 0.020 seconds. Thus, \method{} is not faster than every token-statistic baseline in every setting, but it remains in the same low-latency range while generally achieving higher AUPR in the main comparisons. Across backbones, MTP, MTE, and PP range from 0.004 to 0.042 seconds, whereas MCSE, MCNSE, and the SelfCheckGPT variants range from 28.347 to 353.800 seconds because they use sampled outputs or additional verification. P(True) and VC also require another model interaction.

The table excludes the generation pass shared by all methods. For \method{}, the reported time covers representation construction and probe application after hidden states have been retained. It also excludes the earlier cost of collecting labels and fitting one probe per backbone.

Once trained, the per-backbone probe adds little latency and no auxiliary decoding. Training-free baselines remain easier to deploy when block labels or hidden-state access are unavailable.

\FloatBarrier

\section{Limitations}

The comparison does not hold supervision fixed: \method{} needs block labels and a separate probe for each backbone, whereas the baselines are training-free. Differences in hidden-state dimensions and geometry also prevent direct probe reuse across model families. Transfer varies by source--target pair and is less consistent for reasoning-oriented backbones. Labels combine execution evidence with human root-cause judgments; discussion improves agreement, but propagated failures and interacting blocks can still be ambiguous. Our evaluation is limited to function-level, step-wise generations in Python and C++. Free-form edits, repository-scale tasks, other languages, and closed models may behave differently.

The protocol assumes greedy, explicitly structured generations with clear description--code boundaries. Interactive editing, unconstrained responses, or malformed markers require another segmentation method. AUPR evaluates ranking rather than probability calibration. The probes reveal correlations in frozen representations; they do not show that the generator uses the same features to choose its output. The single qualitative case illustrates localization but does not establish how often that behavior occurs.

\section{Conclusion}

Our primary results come from target-domain transfer after configuration selection by source-domain ID test AUPR. Applied unchanged without using target labels for selection, \method{} achieves the highest target AUPR among the methods compared in 12 of 16 reported cross-dataset cases and in 11 of 12 cases on non-reasoning backbones. Results on reasoning-oriented backbones are mixed, and language transfer depends on direction. Source-selected hidden-state probes can therefore retain information about local errors in new target settings, but the results do not establish universal robustness.

On the ID test partition used for both selection and reporting, the selected probes lead in 27 of 28 reported cases, with a median relative improvement of 59.7\% over the best baseline. These ID results may be optimistic and are not an independent performance estimate. Exploratory analyses most often favor LightGBM with code-span pooling at mid-to-late layers, while reusing generation-time hidden states keeps scoring overhead below that of sampling-based methods.

As an information-quality diagnostic for code produced by foundation models, hidden-state probing can identify regions for testing and human review. It does not generate code and complements rather than replaces verification. Future work should reduce label requirements, improve transfer, and combine local hidden-state signals with execution or retrieval evidence.

\FloatBarrier
\section*{Acknowledgment}
OpenAI Codex assisted with restructuring, condensation, and language revision
of the title, abstract, and Sections~I--VII, and with preparing the workflow
diagram in Fig.~\ref{fig:codelup_workflow}. The authors remain responsible for
all technical claims and final content.

\newpage
\bibliographystyle{IEEEtran}
\bibliography{ref_ieee}


\end{document}